# Coherence Protection of Vanadium Spins in Silicon Carbide

S. Abi Mershed[1], T. Astner[1*], P. Koller[1,2], M. Ziino[3], D. Wirtitsch[1], S. Putz[1], and M. Trupke[1,†]

*[1]Institute for Quantum Optics and Quantum Information (IQOQI Vienna), Austrian Academy of Sciences, Vienna, Austria*

*[2]University of Vienna, Faculty of Physics & Vienna Doctoral School in Physics, Vienna, Austria*

*[3]University of Turin, Physics Department & Istituto Nazionale di Fisica Nucleare (INFN) Sezione di Torino, Turin, Italy*

Spin centers in crystals are prime candidates for spin-photon interfaces. However, host spin baths, material inhomogeneities, and extrinsic noise can cause rapid dephasing, limiting the performance of such devices. We demonstrate millisecond-scale spin coherence time for a macroscopic ensemble of neutral vanadium in commercial silicon carbide with natural isotopic abundance. Operating at a Zero-First-Order-Zeeman (ZEFOZ) clock transition, a single-pulse Hahn echo sequence suppresses dephasing due to inhomogeneous broadening, significantly increasing the coherence time from $T_2^* = (647 \pm 18)$ ns to $T_2^{Hahn} = (1.45 \pm 0.21)$ ms. Decoupling sequences with multiple pulses allow to further extend the timescale to $T_2 > 20$ ms, by protecting the system from noise at moderate frequencies of up to ~1 kHz. These findings provide support to the ascent of silicon carbide as a high-performance platform for quantum technology.

Quantum networks allow the distribution of quantum information and entanglement across spatially separated nodes [1–3], enabling applications in secure communication [4,5], distributed quantum computing [6,7], and networked sensing [8–10]. Central to their realization are quantum memories that efficiently interface with photons while preserving quantum coherence over timescales relevant for the networks’ operations. While single-defect nodes avoid inhomogeneous broadening, ensemble-based quantum repeaters (such as DLCZ-type architectures [11–13]) require high optical depths and thus large spin ensembles.

Optically active defects in wide-bandgap materials are leading candidates for such network nodes [14]. In diamond, nitrogen-vacancy (NV) centers feature exceptionally long electron spin coherence time, exceeding one second in isotopically purified material [15,16]. Group-IV color centers offer an alternative candidate with more favorable optical properties: germanium-vacancy (GeV) centers exhibit coherence time exceeding 20 ms [17], though their emission wavelength lies well outside telecommunication bands, while silicon vacancy (SiV) centers combine long-lived electronic and nuclear spin memories [18,19] with demonstrated memory enhanced communication and operation over telecom fiber through quantum frequency conversion [20]. Silicon carbide (SiC) provides an attractive alternative semiconductor platform, benefiting from mature wafer-scale fabrication, seamless device and photonic integration [21,22] and a relatively sparse nuclear spin bath ($^{13}C$ at 1.11%, $^{29}Si$ at 4.67%) provides a quiescent magnetic environment [23]. SiC hosts several promising defects, such as divacancies and silicon vacancies, with long spin coherence time and optical control [21,24,25], alongside nuclear spin coherence exceeding one minute [22]. Nonetheless, simultaneously combining long coherence times, telecom-wavelength emission, large optical depth and scalable fabrication in a single platform remains a challenge.

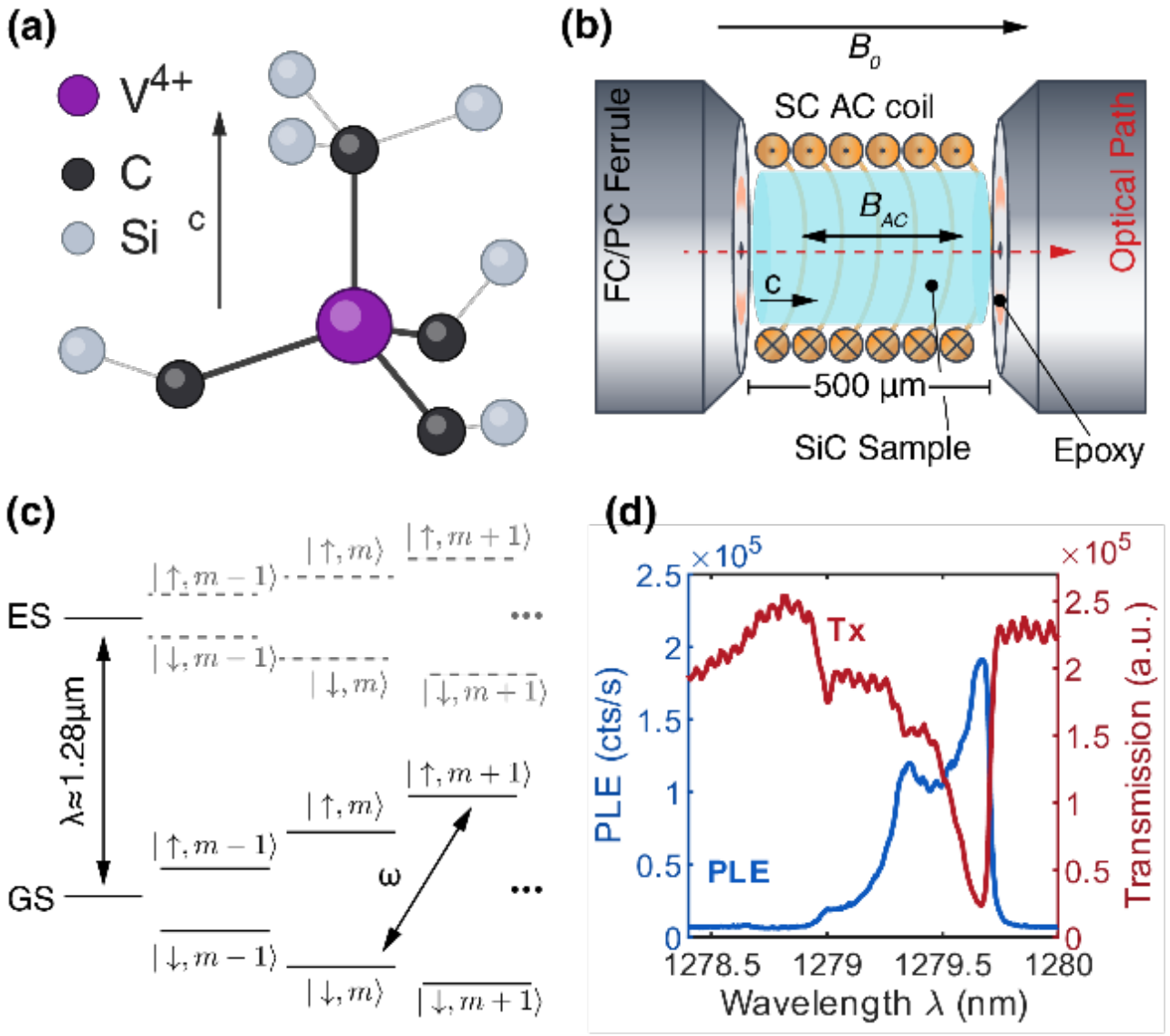

FIG. 1 Experimental setup and optical spectroscopy. (a) Schematic depiction of the $V^{4+}$ centre in SiC where V substitutes a Si atom (purple). (b) Illustration of the used transmission setup. The 500-micron diameter SiC cylinder is placed inside a superconducting microcoil and is mounted between two FC/PC fiber ferrules. After securing the assembly with a standard ceramic fiber mating sleeve (not shown), it is embedded in a superconducting DC coil to apply the static magnetic field. In this configuration, the AC field is parallel to the static bias field $B_0$ and the SiC c-axis. (c) Partial level structure, with the optical transition and one of the strongly allowed spin transition in the lower ground state indicated by arrows. (d) Photoluminescence excitation (PLE, 100 mK, blue, left axis) and infrared transmission (red, 10 K, right axis) recorded as function of excitation wavelength. The strong peak (dip) corresponds to the zero-phonon line (ZPL) transition between GS1 and ES1 manifold, centered around λ≈1279.6 nm. The modulated background in the transmission spectrum is caused by reflections in the optical path.

*Contact author: thomas.astner@oeaw.ac.at

†Contact author: michael.trupke@oeaw.ac.at

Among the SiC defects, the vanadium center ($V^{4+}$) in 4H-SiC (Fig. 1a) stands out due to its bright, spin-dependent emission directly in the telecom O-band ($\lambda \approx 1.28\ \mu m$) [26–28], long spin-lattice relaxation times ($T_1 > 20\ \mathrm{s}$) [27,29], and an intrinsic nuclear spin ($I = 7/2$) that provides a high-dimensional register for qudit encoding [30,31]. Although isotopic purification can suppress host nuclear spin noise [32,22], macroscopic ensembles in material with natural isotopic abundance fundamentally suffer from strain variations and bath-induced dephasing that lead to rapid coherence loss.

In this work, we demonstrate transverse spin coherence times exceeding 20 ms within a macroscopic ensemble of $V^{4+}$ defects embedded in a commercial-grade 4H-SiC substrate. Using fiber-integrated transmission spectroscopy, we target a Zeeman clock transition and apply Carr-Purcell-Meiboom-Gill (CPMG) dynamical decoupling to suppress low-frequency environmental noise. We thereby extend the spin coherence time by more than four orders of magnitude, establishing vanadium in wafer-scale, commercially available SiC as a viable, CMOS-compatible platform for photonic integrated quantum network nodes operating in a telecom wavelength band.

*Results* – Our experiments are performed on an ensemble of vanadium ($V^{4+}$) centers in commercial, semi-insulating 4H-SiC wafers. The material has a vanadium concentration of $1\mathrm{x}10^{17}\ \mathrm{cm}^{-3}$. To interface the emitters, a cylindrical sample with a diameter of 500 μm and height of 500 μm was manufactured with a laser dicer. The resulting pillar is glued between two SMF-28 fiber ferrules. The crystal *c*-axis is aligned with the optical axis given by the fibers, allowing this setup to probe the ensemble in transmission. Microwave driving is implemented via a superconducting RF coil with 6 turns around the sample. The assembly is then embedded in a coaxial DC superconducting solenoid for on-axis $B_0$ magnetic fields and mounted on the mixing chamber stage of a dilution refrigerator. During all spin manipulation experiments, the temperature remained below 100 mK. The setup is illustrated in Fig. 1b, with further details in [33] S1.

The observed transitions of the neutral vanadium center ($V^{4+}$), which replaces a Si site in the SiC lattice (Fig. 1a), are associated with a single, unpaired, d-shell electron ($S$=1/2) coupled to the $^{51}V$ nuclear spin ($I$=7/2). The system has two Kramers doublet ground states (GS1, GS2) and two excited states (ES1, ES2). At dilution refrigerator temperatures (T<100mK), the occupation of the higher-lying GS2 is negligible, allowing to isolate the GS1 to ES1 optical transition.

The system is governed by the spin Hamiltonian, $H = \mu_B \mathbf{B} \cdot \boldsymbol{g} \cdot \mathbf{S} - \mu_n g_n \mathbf{B} \cdot \mathbf{I} + \mathbf{S} \cdot \mathbf{A} \cdot \mathbf{I}$, with **S** and **I** the electronic and nuclear spin operators, respectively. Additionally, $g_n$ and $\boldsymbol{g}$ denote nuclear and effective electron g-factors. **B** denotes the static magnetic field, and **A** is the hyperfine interaction tensor [27,28].

The longitudinal driving geometry, $B_{AC}$ // $B_0$ // c-axis, constitutes a distinctive feature of the vanadium spin system. In conventional electron spin systems with approximately pure Zeeman eigenstates, magnetic dipole moments are predominantly driven by a transverse microwave field ($B_{AC}$ ^ $B_0$), whereas longitudinally driven transitions are strongly suppressed. In vanadium, however, the electronic spin ($S = 1/2$) is strongly coupled to the ($I = 7/2$) nuclear spin. The orbital angular momentum of the d-shell electronic states leads instead to a strong suppression of the transverse g-factors. At low magnetic fields, hyperfine interactions strongly mix the electron-nuclear spin states. Together, these factors cause a modification of the magnetic dipole selection rules [34–36]. Previous ODMR measurements have indeed shown that ground state transitions can be driven predominantly in the parallel configuration, while transverse driving is substantially weaker, confirming that the $xx$ and $yy$ components of the g-tensor are close to zero [37,38,28]. Strain leads to shifts in the magnetic resonance spectrum, and to further modifications of the selection rules, such as weakly-allowed transverse driving of spin transitions [37,36,28].

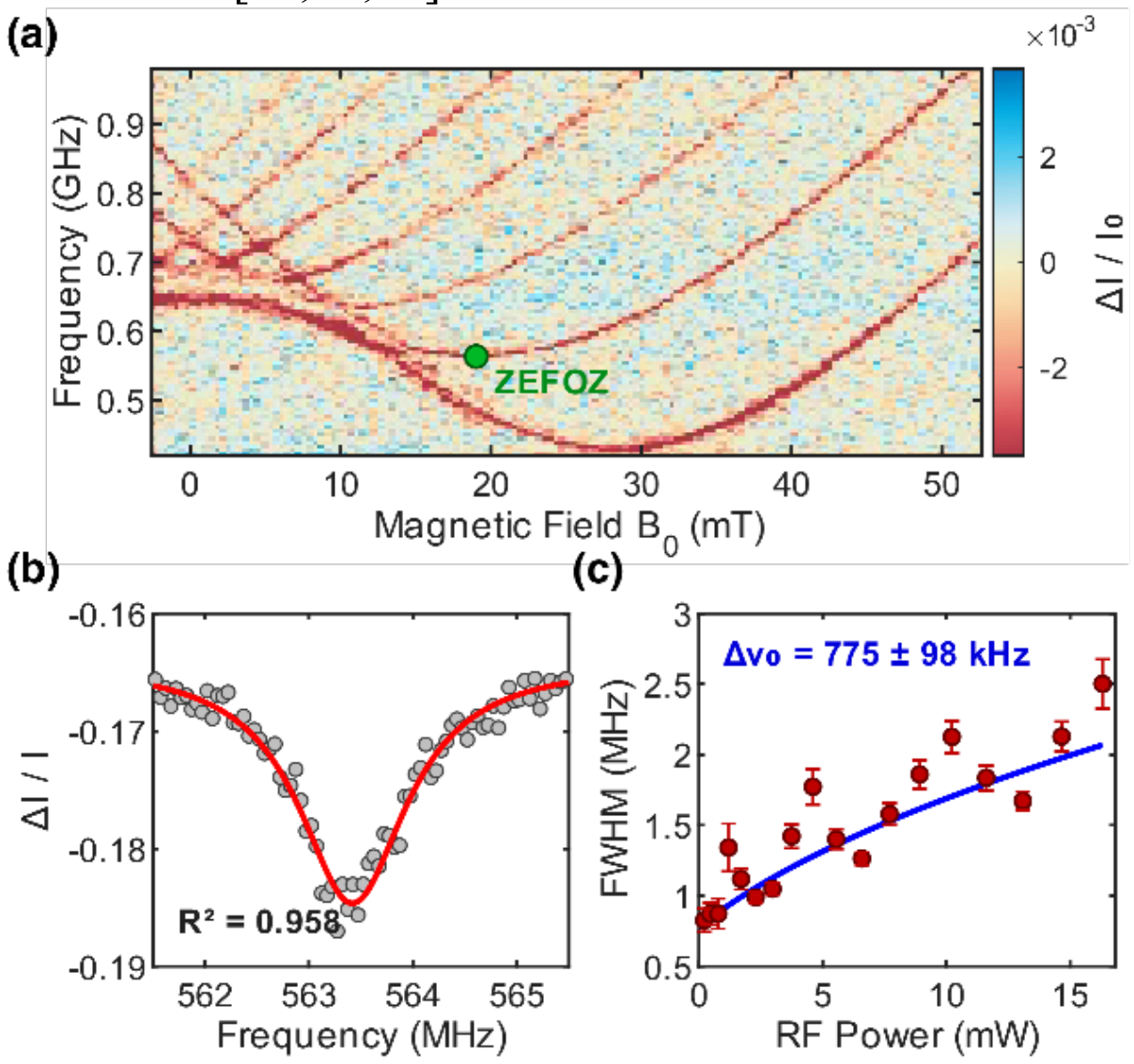

FIG 2. Ground state spectroscopic mapping and low-power lineshape of the vanadium spin ensemble. (a) Continuous-wave ODMR spectrum of the ground state as function of magnetic field $B_0$. The green circle indicates the ZEFOZ clock transition at $B_0$ = 19.44 mT and $f$ = 563.42 MHz. (b) Pulsed ODMR spectrum recorded at the clock transition at drive power 6.6 mW. Solid red line is a weighted Lorentzian fit. (c) Ensemble linewidth (FWHM) as function of microwave drive power applied to the microcoil. The solid blue line is a fit to a power-broadening model, which gives an extrapolated zero-power linewidth of $\Delta\nu_0 = 775 \pm 98\ \mathrm{kHz}$.

In Fig. 1c, a simplified level scheme illustrates the relevant transitions, showing the main optical and spin transitions, respectively.

We probe the ensemble by fiber transmission spectroscopy at $\lambda \approx 1.28$ μm addressing the GS1-ES1 transition [33]. The transmission spectrum is shown in Fig. 1d, together with a photoluminescence excitation measurement. We accomplish spin state initialization via a green laser pulse. This pulse fulfills two roles: repumping the charge state into $V^{4+}$ and resetting the nuclear-electronic spin ensemble into a statistically mixed distribution.

We map the ground state spin transitions via continuous-wave optically detected magnetic resonance (ODMR) as function of the external field $B_0$. Under continuous laser illumination, the spin ensemble is driven with a frequency-stepped microwave (MW) source. A full map presented in Fig. 2a, revealing the rich spin transition structure of the GS manifold.

With this transition map, we can identify a Zero-First-Order-Zeeman (ZEFOZ) clock transition at $B_0=19.44$ mT with a central frequency of $\nu = 563.42$ MHz (marked in Fig.2a). At this point, the differential Zeeman shift vanishes and provides robust first-order protection against environmental magnetic field fluctuations. We target this transition and perform pulsed ODMR measurements with varying MW excitation power to determine the ensemble linewidth. Across all applied microwave powers, the observed spectra are in good agreement with a Lorentzian lineshape (mean weighted $R^2 = 0.88 \pm 0.09$) (Fig. 2b). We find the smallest measured linewidth to be 800 kHz (FWHM). Correcting for residual power broadening, we determine an intrinsic, zero-power linewidth of $\Delta\nu_0 = 775 \pm 98 \text{kHz}$ (see Fig. 2c).

We establish spin control over the 563.42 MHz transition by calibrating our MW drive field via Rabi oscillations. An example of coherent population dynamics with Rabi frequency $\Omega_{\text{Rabi}} = 2\pi \times 2$ MHz, is presented in Fig. 3a. We observe a decay during Rabi driving, on a timescale of $T_{2,\text{Rabi}} = 2.0 \pm 0.1\ \mu\text{s}$. Magnetic field simulations indicate that this decay may not be an intrinsic limitation of the spin system, and is rather caused by spatial $B_{\text{AC}}$ amplitude gradients of the field generated by the microcoil across the probed optical mode volume.

A Ramsey interference measurement is performed by initializing the system in the dark state with an infrared laser pulse, followed by two $\pi/2$ microwave pulses. For this sequence, we apply a stronger field resulting in a Rabi frequency of $\Omega_{\text{Rabi}} = 2\pi \times 5$ MHz. The high MW drive power translates to a Fourier bandwidth for a $\pi$-pulse which is far greater than the inhomogeneous linewidth of the ensemble. We sweep the inter-pulse delay and detuning to the central transition frequency to obtain the complete 2D dataset in Fig. 3b. Fitting the time-domain data with an exponential envelope results in free induction decay inhomogeneous spin dephasing time of $\text{T}_2^* = 647 \pm 18$ ns. Under the Lorentzian line shape assumption, the measured dephasing time corresponds to an inhomogeneous ensemble linewidth of $\Gamma_{\text{FWHM}} = \frac{1}{\pi \times T_2^*} \approx 492 \pm 14$ kHz. This value is narrower than the extrapolated pulsed ODMR linewidth (775 kHz). We attribute this broader ODMR profile to spectral overlap with a weaker, unresolved sub-ensemble transition detuned by ~0.2 MHz, which artificially broadens the frequency-domain resonance but distinctly resolved in the Fourier transform of our time-domain Ramsey and Rabi data (see Supplemental Material [33] Sec. 2).

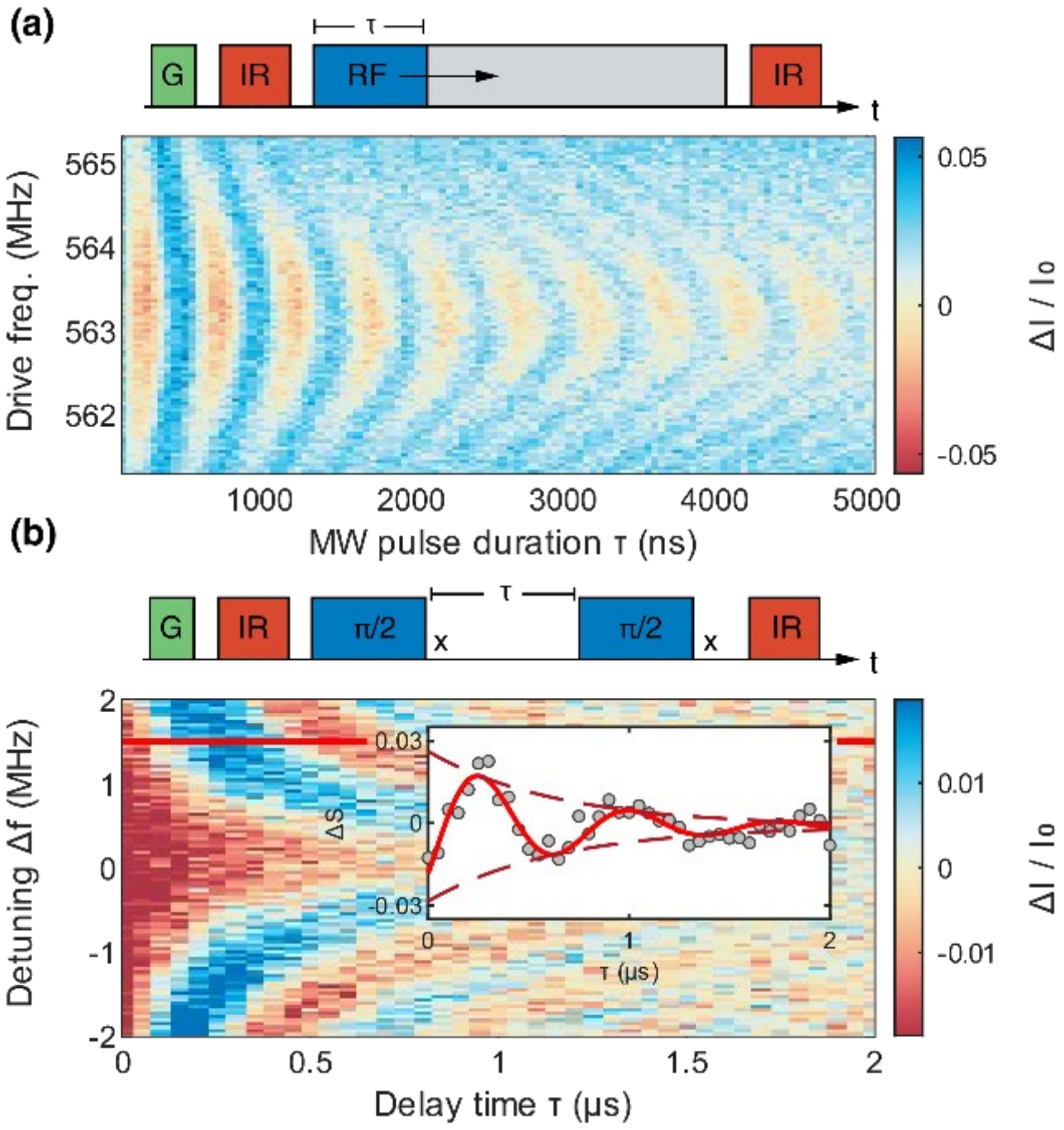

FIG 3. Coherent spin manipulation and inhomogeneous dephasing. (a) Rabi chevron measurement showing coherent population oscillations as function of MW drive frequency and pulse duration $\tau$. The pulse sequence is illustrated above the panel: Following optical initialization (green laser G for reset and resonant IR laser) a MW pulse of certain length is applied. Over the sequence the pulse length varies. The sequence is concluded by an IR readout pulse for differential transmission detection $\Delta I/I_0$. (b) Ramsey free induction decay as function of drive detuning $\Delta f$ from the resonance center ($f_0 \approx 563.4$ MHz) in (a) and pulse delay $\tau$ using two $(\pi/2)_x$ pulses. Inset: Line cut at $\Delta f \approx 1.5$ MHz (indicated by horizontal red line) showing the oscillating signal $\Delta S$ (grey circles) fitted to an exponentially decaying sinusoid (solid red line) with an envelope yielding an ensemble dephasing time of $T_2^* = 647 \pm 18$ ns (dashed curves).

While the zero-power ODMR extrapolation integrates both transitions into a single line, time-domain Ramsey spectroscopy cleanly separates the two components via their distinct oscillation frequencies, allowing us to isolate the dephasing time of the target transition.

To probe the intrinsic coherence properties beyond the static inhomogeneous broadening limit, we implement a single refocusing Hahn echo sequence of the form: $(\pi/2)_x - \tau - (\pi)_y - \tau - (\pi/2)_{\pm x}$ using a differential phase detection scheme (0° and 180°) (see Fig. 4). The acquired data trace is fitted to an exponential decay, resulting in $T_{2,\text{Hahn}} = 1.45 \pm 0.21$ ms. Comparing this value with the measured $T_2^*$ reveals a key property of the ensemble: A single refocusing pulse eliminates inhomogeneous dephasing, extending the coherence time by more than three orders of magnitude.

While the Hahn echo sequence removes the effects of static inhomogeneity, the spin ensemble is still affected by spin bath noise and other environmental fluctuations. To further increase the spin coherence time beyond the single-pulse baseline, we employ Carr-Purcell-Meiboom-Gill (CPMG) dynamical decoupling sequences [39,40]. These sequences consist of an initial $(\pi/2)_x$ state preparation pulse, followed by a train of N periodic refocusing $\pi_y$ pulses which are separated by an inter-pulse delay, $2\tau$, and conclude with a $(\pi/2)_{\pm x}$ projection pulse before the optical readout. Employing a differential phase detection (0° and 180°) cancels common-mode optical intensity fluctuations and baseline offsets. We record the normalized differential coherence decay signal as a function of the total free evolution time $t = 2N\tau$. In Fig. 4a we show datasets of the coherence decay across the pulse numbers $N$=1 to $N$=20. We fit the datasets with a mono-exponential function $S(t) = A_0 \exp(-t/T_2)$ to extract the coherence time. Further details are presented in the Supplemental Material [33] Sec. 3.

With increasing pulse number $N$, high-pass filtering progressively isolates the spin ensemble from low-frequency noise allowing to reach, e.g., $T_2 = 25.0 \pm 7.7$ ms at $N$=20, extending the coherence lifetime $T_2^*$ by a further order of magnitude. The noise suppression mechanism is revealed by the functional dependence of $T_2$ on the decoupling pulse number $N$, presented in Fig. 4b. In the presence of colored dephasing noise described by a power law spectrum $S(f) \propto 1/f^{\alpha}$, dynamical decoupling coherence scales as $T_2(N) \propto N^s$, where the scaling exponent connects to the spectral decay via $s = \alpha/(\alpha + 1)$. A weighted power law fit yields an exponent of $s = 0.75 \pm 0.06$. This scaling indicates slow-bath dynamics, where the refocusing interval is significantly shorter than the correlation time of the environment. A quantitative mapping of the environmental fluctuations can be made by reconstructing the noise spectral density probed by the CPMG filter function. The pulse sequence acts as bandpass filter centered at $f_c \approx 1/(4\tau) = N/(2T_2)$ and the effective noise spectral density sampled at this frequency is directly related to the measured coherence time via $S(f_c) \approx \pi^2/[4T_2(N)]$. Over the accessible frequency window ($f_c \approx 0.3$-$1.5$ kHz), inverting the measured scaling exponent yields an effective spectral decay of $S(f) \propto 1/f^{\alpha}$ with $\alpha \approx 3.0 \pm 0.9$. This falloff hints at low-frequency fluctuations dominating the dephasing dynamics [46,47], which are efficiently filtered out by multi-pulse refocusing. Clear signatures of contributions of the host magnetic spin bath were not observed [32]. Indeed, we expect that small fluctuations in the magnetic environment should have little to no effect on the vanadium spins since the system is operated at a ZEFOZ, and the effect of transverse magnetic field fluctuations is suppressed by the near zero $g_{xx}$ and $g_{yy}$.

In addition to periodic decoupling, we investigated the aperiodic Uhrig dynamical decoupling (UDD) sequence [41]. Unlike CPMG, which uses equally spaced $\pi$ pulses, UDD uses nonuniform $\pi$ pulse spacing optimized to suppress low-frequency dephasing noise to higher order, making it particularly attractive at low pulse numbers. Consistent with this motivation, UDD exhibits higher contrast than CPMG at low pulse numbers ($N \leq 6$), but its contrast decreases rapidly with increasing N as can be seen in Fig. 4c. This behavior originates from the superior noise-filtering efficiency of CPMG at higher pulse counts, compounded by RF drive inhomogeneity, ensemble detuning, and pulse crowding in UDD (details in Supplemental Material [33]). Nonetheless, these measurements highlight that in a low-N regime, UDD provides highly efficient decoupling with economical pulse sequences.

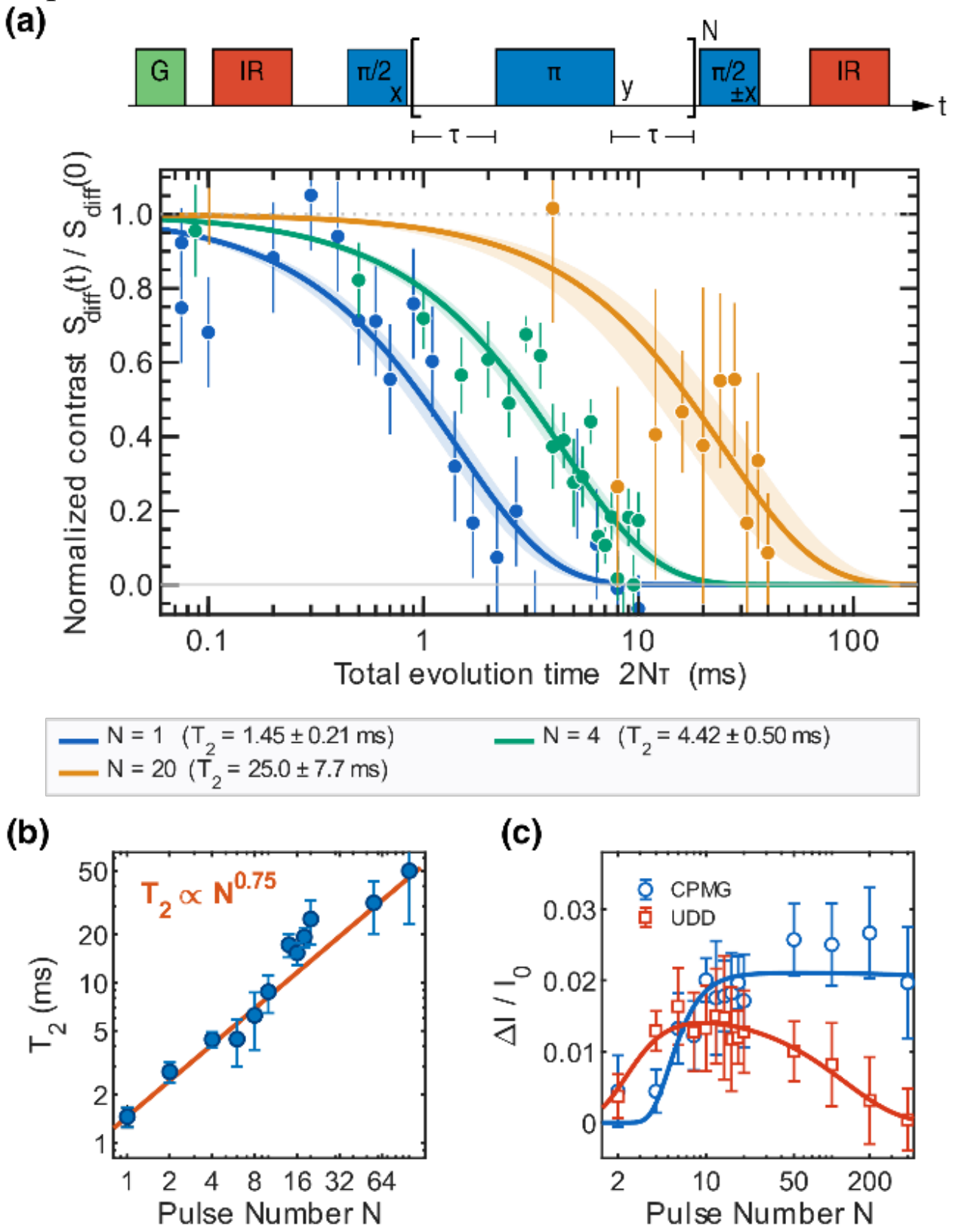

FIG. 4. Dynamical decoupling and coherence protection. (a) Normalized CPMG differential decay traces $S(t)/S(0)$ as a function of total free evolution time $t = 2N\tau$ for representative pulse numbers $N = 1,4$ and 20. Solid curves represent single-exponential fits, $S(t)/S(0) = \exp(-t/T_2)$. (b) Scaling law of the $T_2$ as function of the pulse number $N$ on a log-log scale. The solid orange line is a power-law fit with $T_2 \propto N^{0.75}$. (c) Constant-time decoupling contrast at fixed evolution time $T = 10\ ms$ comparing periodic CPMG with Uhrig dynamical decoupling (UDD), highlighting the transition where CPMG outperforms non-uniform pulse arrangements.

*Conclusion.* - To conclude, we have demonstrated millisecond-scale transverse spin coherence in a macroscopic ensemble of neutral $V^{4+}$ defects in commercial 4H-SiC material using all-fiber telecom transmission spectroscopy. We ascribe the favorable performance to the system’s unique, intrinsic coherence protection properties: the transverse g factors ($g_{xx}$, $g_{yy}$) are close to zero, naturally removing any sensitivity to magnetic noise perpendicular to the symmetry axis.

Pairing this transverse insensitivity with a ZEFOZ clock transition, which suppresses longitudinal ($z$) fluctuations, the spin is efficiently shielded from environmental fields in all spatial dimensions. Finally, the use of decoupling sequences allows to reduce the residual sensitivity of the spins to slowly varying magnetic field fluctuations and removes the effects of static inhomogeneities within the ensemble.

We benchmarked CPMG against UDD and identified the regimes where periodic filtering outperforms non-uniform pulse sequences in this system. CPMG dynamical decoupling allows to reach a suppression of dephasing ($T_2/T_2^*$) approaching five orders of magnitude.

The observed behavior indicates that decoherence is predominantly governed by slow dynamics that can be filtered out exceptionally well. Achieving such long coherence times in unpurified, wafer–scale material removes the requirement for isotopic engineering and highlights vanadium in silicon carbide as an intrinsically protected, CMOS-compatible platform for scalable quantum nodes operating in the telecom O-band.

## ACKNOWLEDGMENTS

This research was funded by the European Union under the Horizon.3.1 Research and Innovation Program under Grant Agreement No. 101186889 (QuSPARC), and the Austrian Research Promotion Agency (FFG) under projects VANESSA_QC (921415) and SPQV (914034). CzechNanoLab Project No. LM2023051 funded by MEYS CR is gratefully acknowledged for the financial support of the sample fabrication at CEITEC Nano Research Infrastructure. This research was funded in whole or in part by the Austrian Science Fund (FWF) [10.55776/COE1]. For Open Access purposes, the author has applied a CC BY public copyright license to any author accepted manuscript version arising from this submission.

# SUPPLEMENTAL MATERIAL

## S1: Experimental Setup

*Optical characterization by transmission and PLE spectroscopy:*

The optical transition of vanadium in SiC was characterized using both resonant absorption and photoluminescence excitation (PLE) spectroscopy, demonstrating that the same transition can be accessed through complementary transmission and fluorescence-based detection schemes.

For the absorption measurement, the excitation laser (EXFO T100S-HP) was scanned across the vanadium resonance while monitoring the transmitted optical intensity through the sample (Thorlabs APD410C). The transmission spectrum was obtained at a temperature of 12 K. At temperatures below 100 mK, spin pumping into the non-resonant state is stronger and hence the contrast of the observed feature is weaker, underlining the efficient initialization into the other non-resonant dark spin state at mK temperatures. The resulting reduction in transmission appears as an absorption dip centered at approximately 1279.6 nm, corresponding to the zero-phonon line (ZPL) transition between the GS1-ES1 manifolds. The slowly varying, oscillatory structure superimposed on the absorption spectrum results from etalon interference produced by multiple interface reflections within the optical path.

The same ZPL is independently observed in PLE, where the excitation wavelength is scanned through resonance and the resulting photoluminescence is detected in the phonon sideband, giving a pronounced resonant enhancement near the same wavelength.

All following measurements were done with a DFB laser diode tuned to 1279.6 nm with a laser power at the sample of 750 nW - 1000 nW.

*CW ODMR:*

Continuous laser illumination depletes the spin state in each sub-ensemble which is sufficiently close to resonance with the laser frequency. Pulses of oscillating magnetic field, $B_{\mathrm{AC}}$, oriented parallel to the static magnetic field, $B_0$, and to the SiC *c*-axis, are applied. The frequency of the pulses, each with a duration of 2 µs and followed by an off period of 2 µs, is stepped across the range shown in Fig 2a. The absorption of the sample increases at MW frequencies which transfer part of the spin population back to one of the depleted states, i.e., whenever the MW frequency is resonant with a ground-state spin transition.

## S2: Pulsed ODMR Power Broadening & 2D FFT Satellite Lines

*Pulsed ODMR line shape:*

The contrast dips in the pulsed ODMR spectra were fitted to a Lorentzian line shape. The least-squares function was statistically weighted point-by-point, with the statistical weight $w_i$ for each discrete frequency point was defined as the inverse of the variance: $w_i = \frac{1}{\sigma_i^2}$, where $\sigma_i$ is the standard error of the mean calculated from repeated measurement traces. To extract the inhomogeneous linewidth without residual power broadening we first plot the full width at half-maximum (FWHM) values extracted from the weighted Lorentzian fits as function of the applied microwave power P. Fitting the standard power-broadening model for a two-level system: $\Delta\nu(P) = \sqrt{\Delta\nu_0^2 + \alpha P}$, with $\alpha$ as proportionality constant, allows us to extrapolate to the unbroadened linewidth, $\Delta\nu_0$.

*Ramsey free induction decay:*

We fit the following two-dimensional stretched exponential decay model to our full dataset:

$Z(\tau, f) = A \cdot \exp\left(-\left(\frac{\tau}{T_2^*}\right)\right) \cdot \cos(2\pi \cdot |f - f_0| \cdot \tau + \phi) + C$, where $T_2^*$ is the inhomogeneous dephasing time and $f_0$ the central transition frequency. Parameters A and C are the signal amplitude and baseline offset. We use a nonlinear least-squares fit, with 65% confidence intervals.

*Spectral evidence for a nearby transition:*

The Fourier transform maps of the experimental Ramsey and Rabi chevrons are shown in Fig.S1 a) and b) respectively. In addition to the dominant resonance, both measurements reveal weak spectral structure associated with a nearby sub-ensemble transition. The secondary feature appears close to the principal resonance in both the driven Rabi response and the Ramsey free-evolution spectrum. This additional spectral feature indicates that the transition investigated in the pulsed ODMR and Ramsey measurements is not completely isolated and may therefore contribute to the detailed resonance line shape and apparent broadening.

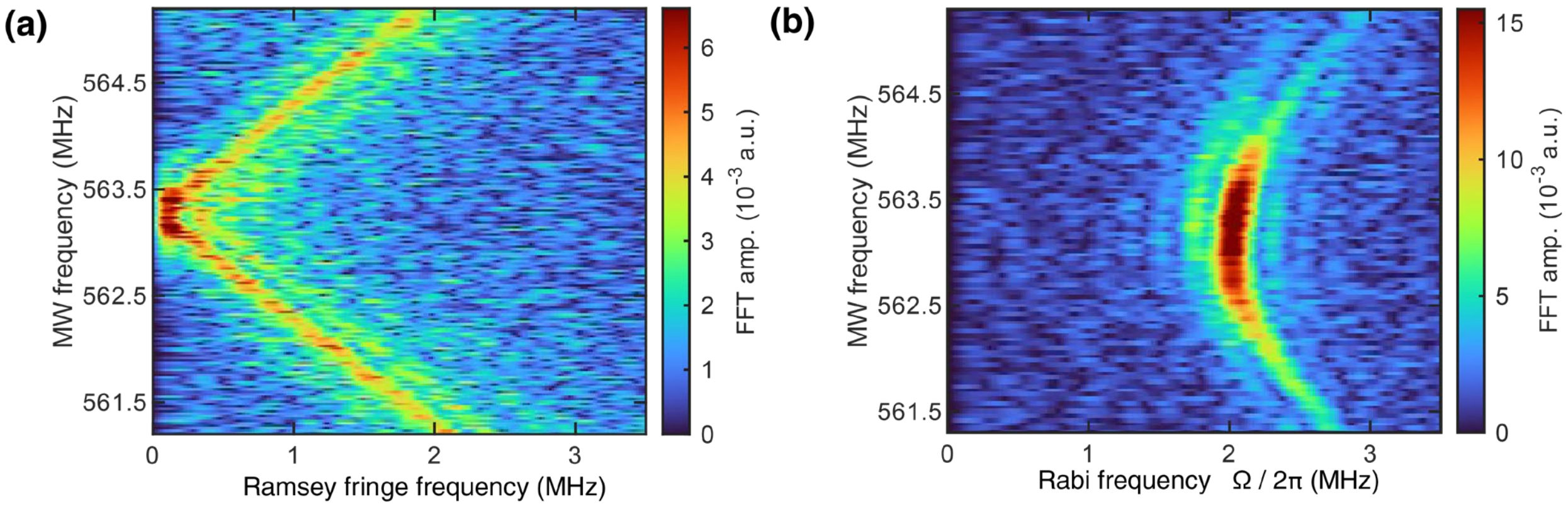

**FIG. S1.** Two-dimensional FFT spectroscopy of coherent spin dynamics. **(a)** Experimental Ramsey fringe frequency map as a function of microwave drive frequency, showing linear detuning branches converging at resonance. A faint second feature is visible. **(b)** Corresponding Rabi FFT map displaying the Rabi frequency dispersion with detuning. Also here, a second faint transition in the vicinity of the main transition is visible.

## S3: Coherence Decay: Sequence Protocol, Differential Readout and Fitting

### *Optical Initialization, Pulse Timing and Phase Cycling*

The spin coherence was measured using a Hahn echo and Carr-Purcell-Meiboom-Gill (CPMG) sequence with a fixed number, *N,* of refocusing pulses and a variable free precession interval t.

The spin was optically prepared using a green 520 nm repump pulse, followed by a 200 ms resonant infrared initialization. The microwave sequence began 20 ms after finishing the initialization. The microwave sequence was defined as:

- Hahn Echo: $(\pi/2)_x - \tau - (\pi)_y - \tau - (\pi/2)_{\pm x}$
- CPMG-$N$: $(\pi/2)_x - \left[\tau - (\pi)_y - \tau\right]^N - (\pi/2)_{\pm x}$, with total evolution time $T = 2N\tau$.

In the microwave sequence, the initial $\pi/2$ pulse prepared a coherent superposition, while the refocusing $(\pi)$ pulses were applied on the $y$-axis. In the CPMG, the first and last free precession intervals had duration $\tau$ whereas consecutive refocusing pulses were separated by $2\tau$. The total free evolution time was therefore defined as $T = 2Nt$..

Calibrated pulse durations were $t_{\pi/2} = 50.4$ ns and $t_{\pi} = 100.7$ ns, generated on a 2.5 GS/s arbitrary waveform generator (0.4 ns timing resolution). For every delay $\tau$ (total free evolution time $T$), measurements were interleaved with final projection pulse phases of $0°$ $(+x)$ and $180°$ $(-x)$. A $50\ \mu s$ infrared readout pulse was applied at a fixed total cycle delay to guarantee that all data points experienced identical optical pumping conditions, for all $\tau$. The sequence delays were randomized across ten independent average blocks (400 repetitions per block) to eliminate slow laser power and cryostat drift correlations.

### *Differential Contrast Construction and Normalization*

The photodiode signal was acquired with an oscilloscope where the voltages were integrated over 500 ns windows at the onset of initialization ($I_\phi$) and readout ($R_\phi$), where $\phi \in \{0, \pi\}$ denotes the microwave phase ($0° = +x$, $180° = -x$) of the final $\pi/2$ projection pulse. A $10\ \mu s$ steady-state window near the end of the initialization pulse ($S_\phi$) provided background offset correction:

- $I_\phi(\text{corrected}) = I_\phi - S_\phi$
- $R_\phi(\text{corrected}) = R_\phi - S_\phi$

The non-differential optical contrast for each phase projection [plotted as the vertical axis Optical Contrast $C_\phi(2\tau)$ in Fig. S2(b)] was calculated as:

$$C_\phi(t) = \frac{R_\phi(\text{corrected})}{I_\phi(\text{corrected})} - 1$$

Because resonant optical pumping induces a transmission dip, $C_\phi(t)$ is negative (ranging between $-0.13$ and $-0.19$). To isolate the spin coherence and eliminate common-mode laser intensity noise, the complementary phase projections were subtracted to define the differential contrast $S_{\text{diff}}(t)$ [plotted as $\Delta I/I_0$ in Fig. 4(b)]:

$$S_{\text{diff}}(t) = \frac{C_0(t) - C_{180}(t)}{2}$$

where $t$ represents the total free evolution time ($t = 2\tau$ for Hahn echo; $t = 2N\tau$ for CPMG-$N$).

Finally, to directly compare coherence decay profiles across different pulse numbers $N$ independent of variation in initial contrast amplitude, each differential decay trace was normalized to its zero-time amplitude, $S_{\text{diff}}(0)$::

$$\text{Normalized contrast} = \frac{S(t)}{S(0)} = \frac{S_{\text{diff}}(t)}{S_{\text{diff}}(0)}$$

This quantity defines the vertical axis Normalized contrast $S(t)/S(0)$ shown in Fig. 4(a) and Fig. S2(c), decaying from $1.0$ to $0$ as a function of total free evolution time $2N\tau$. These data traces were fitted with a mono-exponential function $S(t) = A_0 \exp(-t/T_2)$ to extract the coherence time. While stretched-exponential models yield comparable effective timescales, we use single-exponential fits throughout the main text to avoid multi-parameter regression covariance. Fig. S3 panel a)-i) gives an overview of the measured datasets.

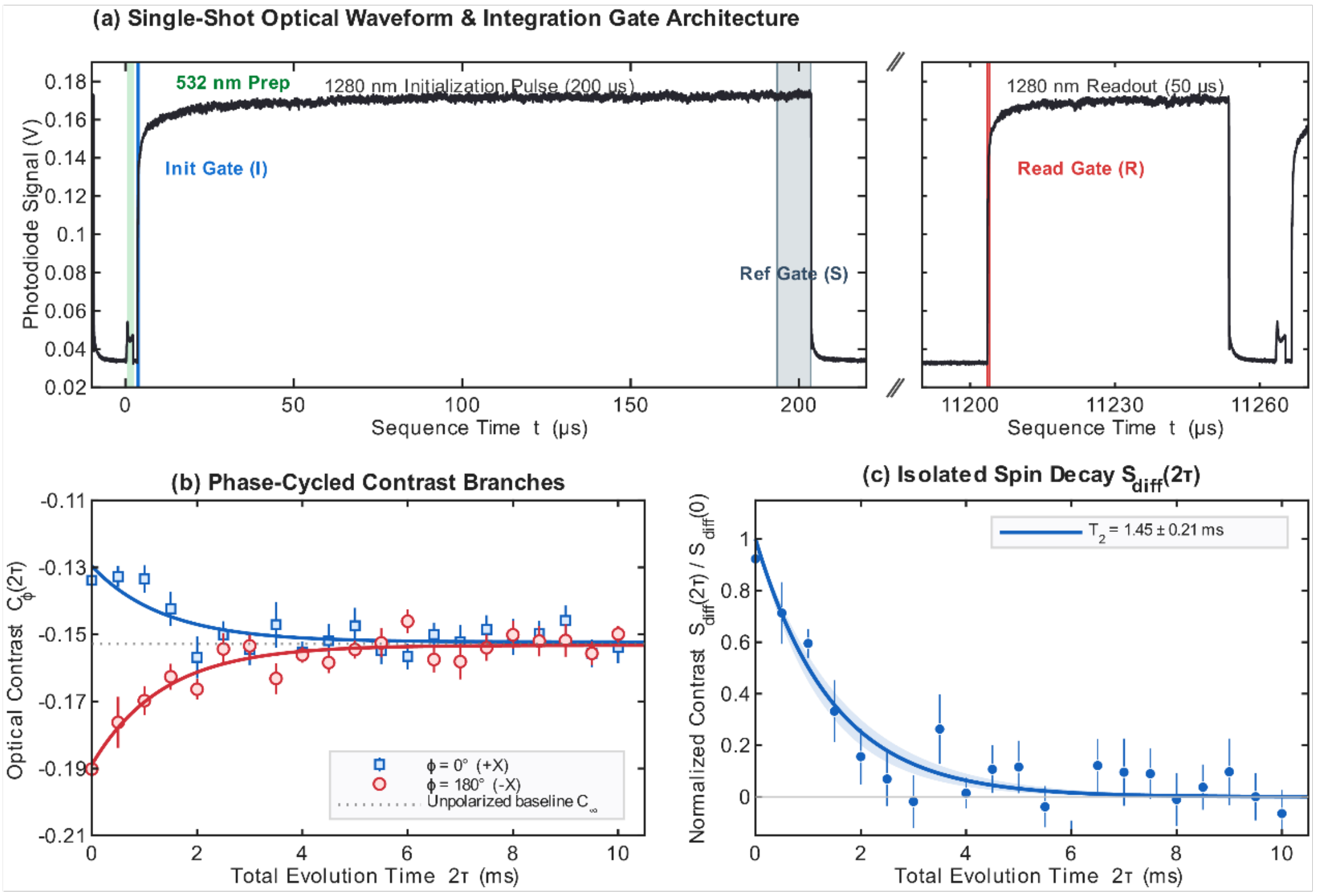

**FIG. S2. Optical readout protocol, phase cycling, and differential contrast construction for Hahn echo ($N = 1$).**

**(a)** Transmission time trace defining the temporal integration windows. A $532\ nm$ green repump pulse precedes resonant initialization by a $200\ \mu s$ laser pulse at $\lambda \approx 1280\ nm$. The initial transmission level $I_\phi$ is integrated over a $500\ ns$ window at the pulse onset (Init Gate, blue shaded area). A $10\ \mu s$ window at the end of the initialization pulse defines the steady-state baseline reference $S_\phi$ (Ref Gate, gray shaded area). Following coherent spin manipulation during the total evolution time $2\tau$, a $50\ \mu s$ read pulse measures the final state $R_\phi$ within a matching $500\ ns$ window (Read Gate, red shaded area). Axis breaks indicate the variable free evolution period.

**(b)** Baseline-corrected optical contrast $C_\phi(2\tau) = [R_\phi - S_\phi]/[I_\phi - S_\phi] - 1$ as a function of total evolution time $2\tau$ for complementary final projection phases $\phi = 0^\circ$ ($+x$, blue squares) and $\phi = 180^\circ$ ($-x$, red circles). The two projections converge toward the unpolarized baseline level $C_\infty \approx -0.153$ (gray dotted line) as spin coherence decays. Solid lines are single-exponential fits to the complementary projections.

**(c)** Normalized differential contrast $S_{\text{diff}}(2\tau)/S_{\text{diff}}(0)$, obtained from the difference $S_{\text{diff}}(2\tau) = [C_0(2\tau) - C_{180}(2\tau)]/2$ and normalized to the zero-time amplitude. The differential subtraction eliminates common-mode laser intensity fluctuations and baseline offsets. A single-exponential fit (solid curve) yields a Hahn echo transverse spin coherence time of $T_2 = 1.45 \pm 0.21$ ms (shaded area represents the $68$ confidence interval). All error bars denote the standard error of the mean over ten independent measurement blocks

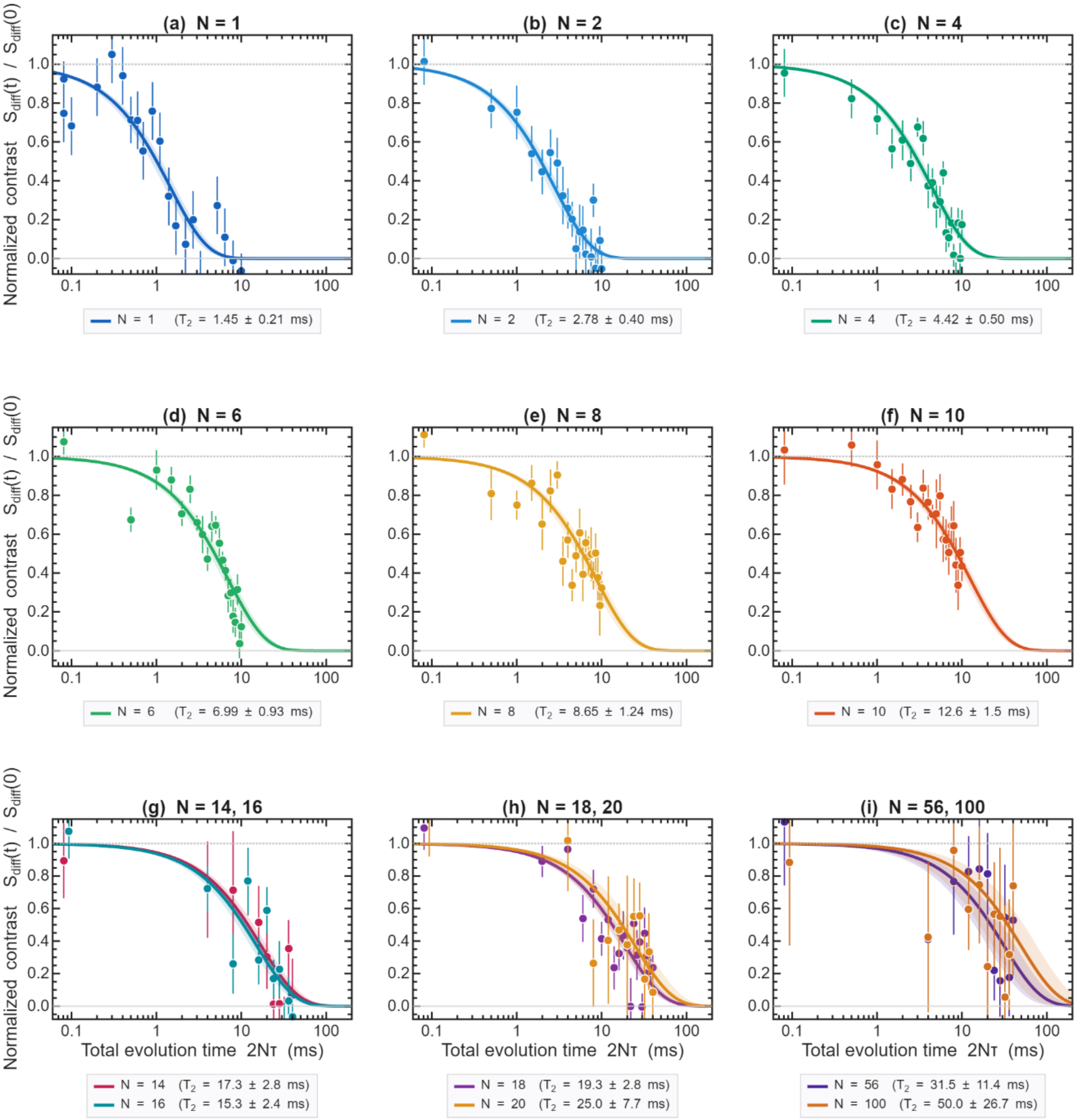

**FIG. S3. Overview of CPMG coherence decays across pulse numbers $N$.**
(a)–(i) Normalized spin echo contrast $S_{\text{diff}}(t)/S_{\text{diff}}(0)$ as a function of total evolution time $2N\tau$ for CPMG sequences with pulse numbers ranging from $N = 1$ to $N = 100$. Data points and error bars represent the mean normalized contrast and standard error across readout acquisitions. Solid curves are mono-exponential fits $S(t) = \exp(-t/T_2)$, with shaded ribbons indicating the corresponding $1\sigma$ fit confidence intervals. Fitted coherence times $T_2$ and parameter uncertainties are listed in the legends below each panel.

## S4: Constant-Time Decoupling – CPMG vs. UDD

### *Constant time dynamical decoupling pulse number sweep*

To directly investigate how dynamical decoupling performance depends on the number and temporal arrangement of refocusing pulses, we performed constant time N-sweep measurements for both CPMG and UDD. In these measurements, the total free evolution time (T) was held fixed at 10 ms while the number of refocusing p-pulses, denoted by N, was varied. We used the following list of values for *N*: 2, 4, 6, 8, 10, 12, 14, 16, 18, 20, 50, 100, 200, 400 and 600.

For CPMG, the inter-pulse delay was adjusted according to t = $\frac{T}{2N}$, producing uniformly spaced refocusing pulses, whereas in UDD the *N* refocusing pulses were placed nonuniformly within the same total evolution time window according to the Uhrig timing prescription [41]. Holding *T* fixed isolates the effects of pulse number and pulse placement from the trivial effect of simply increasing the total evolution duration. An increase in differential contrast with increasing $N$ directly reflects improved preservation of coherence as the decoupling sequence suppresses progressively higher frequency components of the environmental noise. Conversely, saturation or contrast reduction at large $N$ provide a sensitive indication of practical limitations, such as accumulated pulse imperfections.

To investigate the dependence of the measured optical contrast on the number of dynamical decoupling pulses in Fig. 4c of the manuscript, we employed a phenomenological fitting model motivated by the independently measured CPMG coherence time versus pulse number scaling where the CPMG coherence times were found to follow a power law dependence of $T_2(N) \propto N^s$ with $s = 0.75$ (see Fig. 4b). Within the filter function formalism, and having a dephasing noise characterized by approximately a power law spectral density $S(\omega) \propto \frac{1}{\omega^{\alpha}}$, the CPMG decoherence exponent takes the approximate form $\chi(T, N) = \kappa \frac{T^{\alpha+1}}{N^{\alpha}}$ [42,43], where $\kappa$ is a proportionality constant related to the noise strength, $T$ is the total free evolution time, and $N$ is the number of refocusing pulses. Defining the coherence time through $\chi(T_2, N) = 1$ yields $T_2(N) \propto N^{\frac{\alpha}{\alpha+1}}$. Therefore, the experimentally observed scaling exponent $s = 0.75$ corresponds to an effective exponent $\alpha \approx 3$. This motivates a cubic inverse pulse number dependence of the dephasing exponent $\chi(T, N) = \kappa \frac{T^4}{N^3}$. Since the pulse number-dependent contrast measurements were performed at a fixed total free-evolution time $T = 10$ ms, the time-dependent factor can be absorbed into the constant $\kappa$, resulting in $\chi(N) = \frac{\kappa}{N^3}$ for the CPMG case. To account for the experimentally observed reduction in contrast at larger pulse numbers, an additional exponential attenuation term, $e^{-\epsilon N}$, was introduced to phenomenologically represent pulse number dependent losses. The resulting fitting function for the CPMG thus becomes $S_{CPMG}(N) = C + Ae^{(\frac{-\kappa}{N^3} - \epsilon N)}$ where $A$ denotes the contrast amplitude scale, $C$ is the background offset, and $\epsilon$ is the effective pulse-dependent loss coefficient. Fitting the CPMG contrast yields $A = 0.0211$, $\kappa = 131.25$, an optimal pulse count of $N_{\text{opt}} \approx 54.4$, and an effective pulse error of $\epsilon_{\text{CPMG}} \approx 0.0045\%$ ($\epsilon = 4.5 \times 10^{-5}$, corresponding to an effective control fidelity of $\mathcal{F}_{\text{CPMG}} \approx 99.9955\%$, with $R^2 = 0.757$). For UDD, analogues phenomenological fitting function was employed, with the dephasing term written as $\frac{\kappa}{(N+1)^3}$ [42]. The resulting UDD fitting function therefore becomes $S_{UDD}(N) = C + Ae^{(\frac{-\kappa}{(N+1)^3} - \epsilon N)}$. The corresponding fit for UDD yields $A = 0.0155$, $\kappa = 31.26$, an optimal pulse count of $N_{\text{opt}} \approx 9.5$, and an effective error per pulse of $\epsilon_{\text{UDD}} \approx 0.7860\%$ ($\epsilon = 7.86 \times 10^{-3}$, corresponding to $\mathcal{F}_{\text{UDD}} \approx 99.2140\%$, with $R^2 = 0.942$).

## S5: Contrast Dependence on Pulse number

The contrasting behaviors observed for the UDD and CPMG sequences in Fig. 4c can be understood by considering the combined effects of the environmental noise spectrum, ensemble inhomogeneity, and the temporal distribution of the refocusing pulses.

From the measured CPMG coherence times, the characteristic filter frequency, $f_c \approx \frac{N}{2\,T_2(N)}$, lies in the sub-kHz range, approximately between 0.2 and 0.3 kHz, suggesting that the dynamical decoupling measurements probe the relatively slow components of the dephasing environment. Although this estimate provides a characteristic frequency sampling scale of the environmental noise spectrum rather than a direct measurement, it motivates examining the low-frequency filtering properties of the two sequences.

In this regime, the different filter functions of CPMG and UDD become particularly relevant. UDD is designed to achieve high order suppression at low frequencies with its filter function $F_{\text{UDD}}(wT)$ μ $(\omega T)^{(2N+2)}$ for $w < 2/T$ and can be particularly advantageous for noise spectra with a sharp high-frequency cutoff. In contrast, periodic sequences such as CPMG provide a comparatively broader low-frequency suppression region, with a characteristic filtering function $F_{\text{CPMG}}(wT)$ μ $\frac{(\omega T)^4}{(2N)^4}$ for $w < (2N/T)$, where the filtering frequency increases as the inter-pulse separation $T/N$ decreases. While UDD achieves higher-order cancellation near zero frequency, CPMG can achieve a more favorable overlap with noise spectra extending gradually toward higher frequencies, particularly those with soft spectral cutoffs [41–44].

A pronounced decrease in UDD contrast is observed around $N = 6$, compared with a substantially later decrease for CPMG around $N = 200$. This difference may arise from the distinct spectral filtering properties of the two sequences, as stronger suppression of low-frequency noise does not necessarily translate into improved coherence over the full experimentally relevant noise spectrum [42–45]. Experimental imperfections, including detuning and spatial inhomogeneity of the $B_{AC}$ driving field across the ensemble, may additionally contribute to the faster degradation of UDD [46–48]. Such inhomogeneities introduce rotation axis and rotation angle errors, consistent with the observed damping in our Rabi oscillations (see Fig. 3a). While the periodic pulse spacing of CPMG can favor cancellation of certain control errors, the aperiodic intervals of UDD can modify their accumulation and interference. Furthermore, the increasingly short inter-pulse intervals near the edges of UDD sequences may introduce additional sensitivity to finite pulse durations and timing constraints at larger pulse numbers, thus contributing more to the loss of contrast at high number of pulses. Therefore, the observed difference in performance likely reflects a combination of sequence-dependent noise filtering and control imperfections, although their relative contributions remain undetermined.